\documentclass[aps, superscriptaddress,amsmath,amssymb,twocolumn,amsfonts,floatfix,longbibliography]{revtex4-2}
\usepackage{mathtools}
\usepackage{braket}
\usepackage[dvipsnames]{xcolor}
\usepackage{float}
\usepackage{subfigure}
\usepackage{upgreek}
\usepackage{pgffor}
\usepackage{silence}
\usepackage[colorlinks=true,linktoc=page,linkcolor=blue,citecolor=magenta,urlcolor=Fuchsia]{hyperref}
\usepackage[normalem]{ulem}
\usepackage{sidecap,tikz}
\usepackage{orcidlink}
\usepackage{makecell}
\usepackage{mathrsfs}
\usepackage{comment}
\usepackage{amssymb}
\usepackage{multirow}
\usepackage{makecell}
\usepackage{booktabs}
\usepackage{hhline}
\usepackage[normalem]{ulem}

\newcommand{\beq}{\begin{equation}}
\newcommand{\eeq}{\end{equation}}
\newcommand{\bea}{\begin{eqnarray}}
\newcommand{\eea}{\end{eqnarray}}

\mathchardef\mhyphen="2D

\newcommand{\ba}{\begin{array}}
\newcommand{\ea}{\end{array}}

\renewcommand{\vec}[1]{\mathbf{#1}}

\begin{document}

\title{Thermopower sign reversal near a Lifshitz transition in Sr$_2$RuO$_4$: Effects of impurity and electron–electron scattering}

\author{Karthik V}
\email{karthik.v@iitgn.ac.in}
\affiliation{Department of Physics, Indian Institute of Technology Gandhinagar, Gujarat 382355, India}

\author{Neelanjan Chakraborti
\orcidlink{0009-0004-5710-0739}}
\affiliation{Department of Physics, Indian Institute of Technology Kanpur, Uttar Pradesh 208016, India}

\author{Abhisek Samanta
\orcidlink{0009-0002-5935-8093}}
\email{abhisek.samanta@iitgn.ac.in}
\affiliation{Department of Physics, Indian Institute of Technology Gandhinagar, Gujarat 382355, India}

\author{{Sudeep Kumar Ghosh}\,\orcidlink{0000-0002-3646-0629}}
\email{skghosh@iitk.ac.in}
\affiliation{Department of Physics, Indian Institute of Technology Kanpur, Uttar Pradesh 208016, India}

\date{\today}

\begin{abstract}
Sr$_2$RuO$_4$ is a multiband correlated metal with unconventional superconductivity and anomalous normal-state transport. Strain- and doping-induced Lifshitz transitions drive the $\gamma$-band van Hove singularity (VHS) through the Fermi level. Near the transition, thermopower changes from negative at low temperatures to positive upon warming, a behaviour often attributed to particle--hole-asymmetric non-Fermi-liquid scattering. Here, we show that this anomaly emerges within a conventional Fermi-liquid quasiparticle framework. Using a three-band tight-binding model under $c$-axis and uniaxial strain, we solve the linearised Boltzmann equation with the full intraband impurity collision operator and electron--electron scattering. A constant relaxation time instead yields positive thermopower, despite the transport-function changing curvature near the VHS. In contrast, a density-of-states-dependent impurity scattering rate creates a kink-like minimum in the transport function, producing a positive peak and a negative dip as the chemical potential crosses the VHS. Particle--hole asymmetry within a few $k_{\mathrm B}T$ of the chemical potential drives the negative low-temperature response, while higher-energy hole-like contributions reverse its sign upon warming. The response is dominated by the $\gamma$-band and is strongly anisotropic under uniaxial strain. The sign reversal is captured by an energy-dependent relaxation time and persists with the full intraband collision operator, while electron--electron scattering mainly modifies its magnitude. Our results are consistent with measurements on La-doped Sr$_2$RuO$_4$ in sign, magnitude, and characteristic temperature scale. Thus, thermopower sign reversal near a Lifshitz transition need not signal a breakdown of Fermi-liquid quasiparticles, but can emerge from multiband nature and energy-dependent elastic scattering near a VHS.
\end{abstract}

\maketitle

\section{Introduction}
Multiband correlated electron systems with competing orbital degrees of freedom at low energies constitute a rich platform for investigating the interplay between electronic correlations, orbital hybridization and Fermi surface (FS) topology. Prominent examples include nickelates~\cite{Wang2025}, ruthenates~\cite{Cao199976}, cuprates~\cite{DagottoRevModPhys.66.763}, and iron-based superconductors. The coexistence of multiple bands with distinct orbital characters, bandwidth and correlation strength give rise to a variety of complex emergent phenomena, including unconventional superconductivity~\cite{PALeeRevModPhys.78.17}, orbital selective Mott transition~\cite{MediciPhysRevLett.102.126401}, and anomalous thermoelectric response~\cite{KotaniPhysRevB.59.14723}. In particular, the orbital dependence of quasiparticle renormalization and scattering can substantially modify the relative contributions of FS sheets to charge and heat transport, resulting in transport response that cannot be explained solely from the underlying band structure.

Among these materials, Sr$_2$RuO$_4$ represents a paradigmatic quasi-two-dimensional material with a layered perovskite structure closely related to that of cuprates~\cite{MackenzieRevModPhys.75.657}. Its low energy electronic structure is derived from Ru $4d$ $t_{2g}$ orbitals giving rise to three distinct Fermi-surface sheets conventionally denoted by $\alpha$, $\beta$ and $\gamma$~\cite{Mackenzie2017}. Angle resolved photo emission spectroscopy (ARPES) and quantum-oscillation measurements have established that $\alpha$-band is hole like whereas $\beta$ and $\gamma$ bands are electron like in the unstrained material. The $\alpha$ and $\beta$ bands originate from the hybridized quasi-one dimensional $d_{xz}$ and $d_{yz}$ orbitals, while the two-dimensional (2D) $\gamma$ band originate predominantly from the $d_{xy}$ orbital
~\cite{FujitaPhysRevLett.76.3786,MaenoPhysRevLett.85.5194}. Despite exhibiting a coherent Fermi-liquid (FL) normal state at sufficiently low temperatures, Sr$_2$RuO$_4$ displays substantial orbital-dependent quasiparticle mass renormalization and scattering, reflecting the combined influence of multiorbital electronic correlations and Fermi-surface geometry~\cite{Mackenzie2017,XuPhysRevLett.101.057002,MediciPhysRevLett.102.126401}. These features make Sr$_2$RuO$_4$ an ideal system for examining the relationship between electronic structure, scattering processes, and transport phenomena.

Sr$_2$RuO$_4$ also exhibits unconventional superconductivity below a transition temperature of approximately $T_c=1.5$ K, which can be enhanced to about $3.5$ K under uniaxial stress in the vicinity of a strain-induced Lifshitz transition~\cite{LUKE2000373,doi:10.1126/science.1248292,MaenoJPSJ.93.062001,Steppkescience.aaf9398}. Although the microscopic nature and symmetry of the superconducting order parameter remain subjects of ongoing investigation~\cite{chronister2021evidence,MackenzieRevModPhys.75.657,IshidaJPSJ.89.034712, Grinenko2021,StevenPhysRevResearch.1.033108}, the normal-state electronic properties provide important insights into the underlying correlated electronic structure~\cite{HusseyPhysRevB.57.5505,GilbertJPSJ.67.385}. In particular, the proximity of the $\gamma$ band to a VHS associated with saddle points near the Brillouin-zone boundary makes the system highly susceptible to changes in carrier concentration and lattice strain~\cite{Sunko2019,YShengpnas.2020492118,Jerzembeck2022}. There is also ongoing debate regarding the modification of quasiparticle picture near the Lifshitz transition~\cite{JBuhmann_PhysRevB.88.245128}. By tuning the chemical potential through the van Hove energy, either through mechanical strain~\cite{NishimuraPhysRevLett.122.226601,SenPhysRevMaterials.4.104802} or chemical substitution~\cite{OkamotoPhysRevB.81.121102, KwonPhysRevLett.123.106401,HunterPhysRevLett.131.236502}, the topology of the $\gamma$ Fermi surface can be modified, driving a Lifshitz transition from an electron like to a hole like configuration. Such a reconstruction is accompanied by a strong modification of the electronic density of states (DOS), quasiparticle velocities, and the available phase space for scattering, all of which can significantly modify the charge and heat transports~\cite{lifshitz1960anomalies,Hermanscience.1159725,HicksPhysRevLett.120.076602,StangierPhysRevB.105.115113}.

Seebeck coefficient is an important transport coefficient that provides alternative probes of electronic structure and quasiparticle scattering~\cite{Jonson1980, Grissonnanche2024}. The thermopower is sensitive to the particle-hole asymmetry of the conductivity near the Fermi level~\cite{GourgoutPhysRevX.12.011037,silva2023effects,roy2026finite,roy2024sign}. Recent measurements have shown that close to a Lifshitz transition the thermopower displays anomalous behaviour not captured by constant-relaxation-time band-structure calculations~\cite{Nishinakayama_PhysRevResearch.6.023222}. In particular, the electrical resistivity significantly deviates from the normal Fermi liquid $T^2$ behavior in the vicinity of a VHS, considering a single band model associated with $\gamma$ sheet and tuning the system through a Lifshitz transition by uniaxial strain or varying the  chemical potential~\cite{FHerman_PhysRevB.99.184107}. Their analysis further revealed that anomalies in the transport coefficients near the VHS are sensitive to changes in Fermi surface topology and scattering phase space. 

Recently, the thermoelectric response of electron-doped Sr$_{2-y}$La$_y$RuO$_4$ was investigated, revealing a Lifshitz transition near the critical La concentration $y_c \simeq 0.2$~\cite{Nishinakayama_PhysRevResearch.6.023222}. The measurements revealed a negative enhancement of the Seebeck coefficient near the critical concentration, which is not reproduced by constant-relaxation-time calculations or a simple two-dimensional neck-disruption model with elastic scattering. The latter predicts comparable positive and negative thermopower peaks on opposite sides of the Lifshitz transition, leading to the proposal of a skewed non-Fermi-liquid state with particle-hole-asymmetric inelastic scattering as a possible explanation~\cite{Nishinakayama_PhysRevResearch.6.023222}. More recently, a microscopic study of the strain-tuned $\gamma$-band revealed strongly momentum-dependent quasiparticle scattering near the Lifshitz transition, with approximately linear-in-$T$ scattering near the van Hove points and $T^{3/2}$ behavior away from them~\cite{Currie2026}. These findings motivate us to ask whether energy- and band-dependent elastic impurity scattering can produce negative thermopower and its temperature-driven sign reversal within semiclassical Boltzmann transport theory.

To address this question, we analyze the thermoelectric response of Sr$_2$RuO$_4$ within a three-band tight-binding model, focusing on the interplay between Fermi-surface reconstruction and different scattering mechanisms. We first employ the relaxation-time approximation (RTA), considering both constant and energy-dependent relaxation times, and show that the latter can produce a negative thermopower and a temperature-driven sign reversal near the van Hove singularity (VHS), which are absent in the constant-$\tau$ limit. Going beyond the RTA, we solve the full energy-dependent impurity collision operator within the intraband approximation and find that the negative low-temperature thermopower and its temperature-driven sign reversal persist for both $c$-axis and uniaxial strain, with a pronounced transport anisotropy in the latter case. An energy-resolved analysis further reveals that these features originate from the particle-hole asymmetry of the transport distribution within the thermal window around the chemical potential, rather than from the Fermi-surface topology or density of states alone. We also find that electron-electron collisions modify the magnitude and temperature dependence of the thermopower without substantially shifting the sign-reversal temperature, while varying the relative impurity scattering strengths of the different bands can further enhance the negative thermoelectric response.

The remainder of this paper is organized as follows. In Sec.~\ref{sec:Model_Method}, we introduce the three-band model (Sec.~\ref{subsec:Hamiltonian}) and the Boltzmann transport formalism, including the relevant collision integrals (Sec.~\ref{subsec:BTE_collison_integrals}). Next in Sec.~\ref{sec:results}, we present the thermopower results for different scattering mechanisms and strain geometries. Finally, we summarize our main findings and discuss future perspectives in the concluding section~\ref{sec:Conclusions}.

\section{Model and methods}
In this section, we first introduce the effective three-band tight-binding Hamiltonian and its strain-induced modifications, followed by the semiclassical Boltzmann transport formalism, including the relevant impurity and electron–electron collision integrals.
\label{sec:Model_Method}
\subsection{Effective multi-band Hamiltonian of Sr$_2$RuO$_4$}
\label{subsec:Hamiltonian}
Sr$_2$RuO$_4$ crystallizes in a body-centered tetragonal
structure with space group $I4/mmm$ \cite{HuangJSSC}.
Its low-energy electronic structure is predominantly derived from the three Ru $4d$ $t_{2g}$ orbitals, namely $d_{xz}$, $d_{yz}$, and $d_{xy}$.
We consider a two-dimensional three-orbital tight-binding Hamiltonian, neglecting the weak interlayer hopping and atomic spin-orbit coupling (SOC).
The Hamiltonian is written as~\cite{YuanPhysRevB.108.014502,VeenstraPhysRevLett.112.127002,StevenPhysRevResearch.1.033108}
\begin{equation}
    \mathcal{H}
    =
    \mathcal{H}_0+\mathcal{H}_{\mathrm{hyb}}\;,
    \label{eq:Hamiltonian}
\end{equation}
where
\begin{equation}
    \mathcal{H}_0
    =
    \sum_{\mathbf{k},\delta,s}
    (\varepsilon_{\mathbf{k}\delta}-\mu)
    \psi_{\mathbf{k}\delta s}^{\dagger}
    \psi_{\mathbf{k}\delta s}
\end{equation}
describes the intraorbital hopping, and
\begin{equation}
    \mathcal{H}_{\mathrm{hyb}}
    =
    \sum_{\mathbf{k},s}
    \varepsilon_{\mathbf{k}ab}
    \left(
    \psi_{\mathbf{k}as}^{\dagger}
    \psi_{\mathbf{k}bs}
    +\mathrm{H.c.}
    \right)
\end{equation}
accounts for the hybridization between the $d_{xz}$ and $d_{yz}$ orbitals. Here, $\delta=a,b,c$ denotes the $d_{xz}$, $d_{yz}$, and $d_{xy}$ orbitals, respectively, $s$ is the spin index, and $\mu$ is the chemical potential. By choosing the in-plane lattice constants $a_x=a_y=a\simeq3.87$ \AA, and the inter layer distance $c/2\simeq6.4$ \AA,  the orbital dispersions are given by
\begin{align}
\varepsilon_{\mathbf{k}a/b}
={}&
-2t_{2}\cos (k_{x/y}a)
-2t_{3}\cos (k_{y/x}a)-\mu_2
\label{eq:disp_ab}
\end{align}
and
\begin{align}
\varepsilon_{\mathbf{k}c}
={}& 
-2t_{1x}\cos (k_x a)
-2t_{1y}\cos (k_y a)-\mu_1\nonumber \\
&-4t_4\cos (k_x a)\cos (k_y a)\;.
\label{eq:disp_c}
\end{align}

The interorbital hybridization is described by
\begin{equation}
    \varepsilon_{\mathbf{k}ab}
    =
    -4t_{5}\sin (k_xa)\sin (k_ya)\;.
    \label{eq:hybridization}
\end{equation}

The tight-binding parameters are chosen as $t_1=0.114t$, $t_2=0.165t$, $t_3=0.08t_2$, $t_4=0.41t_1$, $t_5=0.13t_2$, $\mu_1=1.48t_1$, and $\mu_2=1.08t_2$, with $t=1$ eV~\cite{BurganovPhysRevLett.116.197003}. In the orbital basis $(d_{xz},d_{yz},d_{xy})$, the corresponding single-particle Hamiltonian takes the form
\begin{equation}
\mathcal{H}(\mathbf{k})
=
\begin{pmatrix}
\varepsilon_{\mathbf{k}a}-\mu & \varepsilon_{\mathbf{k}ab} & 0 \\
\varepsilon_{\mathbf{k}ab} & \varepsilon_{\mathbf{k}b}-\mu & 0 \\
0 & 0 & \varepsilon_{\mathbf{k}c}-\mu
\end{pmatrix}\;.
\label{eq:Hamiltonian_matrix}
\end{equation}

Diagonalization of Eq.~(\ref{eq:Hamiltonian_matrix}) yields three bands, conventionally denoted by $\alpha$, $\beta$, and $\gamma$. Here, $\mu_1$ and $\mu_2$ are fixed tight-binding parameters that determine the relative positions of the orbital bands, whereas $\mu$ in Eq.~(\ref{eq:Hamiltonian_matrix}) is the variable chemical potential used to investigate the transport response.

\begin{figure}[t]
    \centering
    \includegraphics[width=0.99\linewidth]{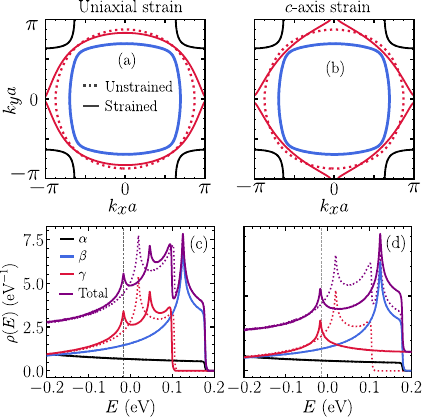}
    \caption{\textbf{Evolution of the Fermi-surface and density of states under $c$-axis and uniaxial strain:} (a)--(b) Fermi-surface contours under $c$-axis strain ($\varepsilon_{zz}\approx-2.5\%$) and uniaxial strain ($\varepsilon_{xx}\approx0.53\%$), respectively, evaluated at a fixed chemical potential $\mu=E_F$. The dotted lines represent the unstrained Fermi surfaces, while the solid lines correspond to the respective strained configurations. Here, the strain is applied only on the $d_{xy}$ orbital associated with the $\gamma$ band. (c)--(d) Density of states (DOS) for the corresponding strain configurations. In both cases, the strain is chosen such that the $\gamma$-band van Hove singularity lies in the vicinity of the Fermi level. }
    \label{fig:FS_strain}
\end{figure}

It has been experimentally observed that the $\gamma$ band undergoes a Lifshitz transition through the saddle points $(0,\pm\pi)$ for a critical value of uniaxial strain~\cite{MarkBarberPhysRevB.100.245139}. Since the most pronounced strain-induced modifications of the Fermi surface occur in the $\gamma$ sheet owing to its proximity to the VHS, we restrict the explicit strain dependence of the hopping parameters to the $d_{xy}$ orbital associated with the $\gamma$ band. The orbital dispersions associated with the $\alpha$ and $\beta$ bands are retained in their unstrained form, while their contributions to the transport coefficients are fully included. Thus, we incorporate the effect of uniaxial strain ($\varepsilon_{xx}$) by modifying the hopping elements associated with the $d_{xy}$ orbital as follows
~\cite{YuanPhysRevB.108.014502}:
\begin{align}
    t_{1j} \rightarrow t_{1}(1-\xi\varepsilon_{jj})\;;\quad t_4\rightarrow t_4\bigl(1-\xi(1-\nu)\varepsilon_{xx}/2\bigr)
\end{align}
where $j=x,y\;$, $\xi=16.5$, $\nu=0.508$, and $\varepsilon_{yy}=-\nu \varepsilon_{xx}$.

First-principle calculations predict a Lifshitz transition under $c$-axis compression at $\varepsilon_{zz}\simeq-2.5\%$~\cite{Jerzembeck2022}, although this transition was not reached within the experimentally investigated strain range. Motivated by this, we investigate the transport response within our phenomenological tight-binding model, where the hopping amplitudes associated with the $d_{xy}$ orbital are modified according to
\begin{align}
t_{1j} \rightarrow t_{1}(1-\eta\nu_0\varepsilon_{zz})\;, \quad
t_4 \rightarrow t_4(1+\eta\nu_0\varepsilon_{zz})\;,
\end{align}
where $\eta=14.5$ and $\nu_0=0.508$ control the strain-induced modifications of the hopping amplitudes.

The evolution of Fermi surface topology under $c$-axis and uniaxial strain is shown in Fig.~\ref{fig:FS_strain} (a) and (b). Throughout this work, we fix the Fermi level at $E_F=-16$ meV, for which the Lifshitz transition occurs at $\varepsilon_{xx}\approx0.53\%$ under uniaxial strain and at $\varepsilon_{zz}\approx -2.5\%$~\cite{Jerzembeck2022} under $c$-axis strain. While the chemical potential generally varies with strain under the fixed-electron-density condition, the present calculations are intended to characterize the transport response along a fixed-chemical-potential trajectory rather than quantitatively reproduce the experimentally observed anomalous thermoelectric response. Further, the evolution of the electronic density of states (DOS), defined as $\rho(\varepsilon)=\sum_{\mathbf{k}}\delta(\varepsilon-\varepsilon_{\mathbf{k}})$, under $c$-axis and uniaxial strain, is shown in Figs.~\ref{fig:FS_strain}(c) and (d), respectively. 

\subsection{Boltzmann transport equation and collision integrals}
\label{subsec:BTE_collison_integrals}
To investigate transport properties, we employ the semiclassical Boltzmann transport formalism, which describes the evolution of the quasiparticle distribution function in the presence of external perturbations and scattering processes~\cite{buhmann2013unconventional}. Let $f(\mathbf{r},\mathbf{p},t)$ denote the nonequilibrium distribution
function, where $\mathbf{r}$, $\mathbf{p}$, and $t$ represent the position, crystal momentum, and time, respectively. Here, $\mathbf{p}=\hbar\mathbf{k}$, where $\mathbf{k}$ is the crystal wave vector appearing in the tight-binding Hamiltonian. The
quasiparticle group velocity in band $m$ is defined as $\mathbf{v}_{\mathbf{p}}^m=\nabla_{\mathbf{p}}\varepsilon_{\mathbf{p}}^m$. Throughout this work, $e>0$ denotes the elementary charge. In thermal equilibrium, the quasiparticle occupations follow the Fermi--Dirac distribution,
\begin{equation}
f_0(\mathbf{p})
=
\frac{1}{e^{\beta(\varepsilon_{\mathbf{p}}-\mu)}+1}\;,
\label{eq:Fermi_distribution}
\end{equation}
where $\beta=(k_B T)^{-1}$, $\varepsilon_{\mathbf{p}}$ is the quasiparticle energy, and $\mu$ is the chemical potential. In the linear-response regime, the nonequilibrium distribution can be expressed as follows,
\begin{equation}
f(\mathbf{p}) \simeq f_0(\mathbf{p}) +f_0(\mathbf{p}) [1-f_0(\mathbf{p})]\phi(\mathbf{p})\;,
\label{eq:linear_distribution}
\end{equation}
where $\phi(\mathbf{p})$ characterizes the response of the quasiparticle distribution to the applied perturbations. The distribution function satisfies the semiclassical Boltzmann transport equation (BTE)~\cite{Ziman1960},
\begin{align}
\left(\frac{\partial}{\partial t}+
\dot{\mathbf{r}}\cdot\nabla_{\mathbf{r}}+
\dot{\mathbf{p}}\cdot\nabla_{\mathbf{p}}\right)
f(\vec{u})= I_{\text{imp}}[f]+I_{\text{ee}}[f] \;,
\label{eq:boltzmann_general}
\end{align}
where $\vec{u}=(\vec{r},\vec{p},t)$ represents the phase space coordinates, $\dot{\mathbf{r}}=\mathbf{v}^m_{\mathbf{p}}=\nabla_{\mathbf{p}}\varepsilon_{\mathbf{p}}^m$ is the group velocity, and $\dot{\mathbf{p}}$ describes the force acting on the system. The left-hand side represents the contribution arising from the temporal and spatial evolution of $f(\vec{u})$ under external fields, whereas the right-hand side arises from different scattering processes.

The simplest approach to treating the collision integral is the relaxation-time approximation (RTA), in which the effect of scattering is described by a characteristic relaxation time $\tau_{\mathbf{p}}^m$. Within this approximation, the collision integral takes the form
\begin{equation}
I_{\text{imp}}[f]\simeq-\frac{f_{\mathbf{p}}^m-f_0(\varepsilon_{\mathbf{p}}^m)}
{\tau_{\mathbf{p}}^m}\;,
\end{equation}
where $f_0$ is the equilibrium Fermi--Dirac distribution. We first consider the constant relaxation-time approximation, in which $\tau_{\mathbf{p}}^m=\tau_0$ is assumed to be independent of momentum, energy, and band index. 
However, near a VHS, the strong energy dependence of the DOS can significantly modify the quasiparticle scattering rate. To incorporate this effect, we consider elastic scattering from local impurities within the Born approximation~\cite{FHerman_PhysRevB.99.184107} by retaining the density-of-states enhancement near the VHS.  For a momentum-independent intraband scattering matrix element, Fermi’s golden rule~\cite{Sakurai2017} yields
\begin{equation}
\frac{1}{\tau^m(\varepsilon_{\vec{p}})}
=
\frac{2\pi}{\hbar}
n_{\mathrm{imp}}
|V_{\mathrm{imp}}^m|^2
\rho_m(\varepsilon^m_{\vec{p}})\;,
\label{eq:impurity_relaxation_time}
\end{equation}
where $\rho_m(\varepsilon)$ is the DOS of band $m$. Consequently, the relaxation time of a band $m$ is inversely proportional to its band-resolved DOS, $\tau^m(\varepsilon)\propto 1/\rho_m(\varepsilon)$.

Although Eq.~\eqref{eq:impurity_relaxation_time} incorporates the energy dependence of impurity scattering, it neglects the coupling between different momentum states through the scattering-in term of the collision integral. To examine the role of these contributions, we subsequently solve the full linearized Boltzmann equation, retaining the momentum dependence of the impurity and electron--electron collision integrals. The impurity collision integral $I_{\text{imp}}$ is expressed as
\begin{align}
I_{\mathrm{imp}}[f_1]
=&-\int_{\mathbf{p}_2}
\Gamma^{\mathrm{imp}}_{12}
\Bigl[
f_1(1-f_2)
-(1-f_1)f_2
\Bigr]\;,
\label{eq:imp_collision}
\end{align}
Here, $i=(n_i,\mathbf{p}_i)$ denotes band index $n_i\in\{\alpha,\beta,\gamma\}$ and crystal momentum $\mathbf{p}_i$, with $f_i=f_{n_i}(\mathbf{p}_i)$ and $\varepsilon_i=\varepsilon_{n_i}(\mathbf{p}_i)$. We use the shorthand notation, $\int_{\mathbf{p}}\equiv\sum_n\int d^2\mathbf{p}/(2\pi\hbar)^2$. The impurity scattering probability is given by~\cite{Ziman1960,AshcroftMermin1976}
\begin{equation}
\Gamma^{\mathrm{imp}}_{12} =\frac{2\pi}{\hbar} n_{\mathrm{imp}}
\left|V^{\mathrm{imp}}_{12}\right|^2
\delta(\varepsilon_1-\varepsilon_2)\;,
\label{eq:imp_rate}
\end{equation}
 Here, $n_{\mathrm{imp}}$ is the impurity concentration and $V^{\mathrm{imp}}_{12}$ denotes the impurity scattering matrix element between quasiparticle states. We consider a local impurity potential that is diagonal in the orbital basis, $\hat V_{\mathrm{imp}}=\mathrm{diag}(V_0,V_0,V_\gamma)$, with equal amplitudes for the $d_{xz}$ and $d_{yz}$ orbitals and a potentially different amplitude for the $d_{xy}$ orbital. In the absence of spin--orbit coupling, the $\alpha$ and $\beta$ bands are formed exclusively from the $d_{xz}$ and $d_{yz}$ orbitals, while the $\gamma$ band originates from the $d_{xy}$ orbital. Consequently, restricting ourselves to intraband scattering, the impurity matrix element in the band basis reduces to
\begin{equation}
V^{\mathrm{imp}}_{12}
=
V_{\mathrm{imp}}^m
F^{mm}_{\mathbf p_1\mathbf p_2}\;,
\qquad
F^{mn}_{\mathbf p_1\mathbf p_2}
=
\left[
U^\dagger(\mathbf p_1)U(\mathbf p_2)
\right]^{mn}\;,
\end{equation}
where $V_{\mathrm{imp}}^\alpha=V_{\mathrm{imp}}^\beta=V_0$ and $V_{\mathrm{imp}}^\gamma=V_\gamma$. Here, $U(\mathbf p)$ is the unitary matrix that diagonalizes the Hamiltonian in Eq.~\eqref{eq:Hamiltonian_matrix}. We restrict the impurity collision operator to intraband scattering processes. Although orbital hybridization permits impurity-induced scattering between the $\alpha$ and $\beta$ bands, these interband contributions are neglected in the present calculations. Unless otherwise specified, we choose $n_{\mathrm{imp}}(V^{m}_{\text{imp}})^2=0.01t_1^2$ for all three bands~\cite{FHerman_PhysRevB.99.184107}. 

Further, interactions between quasiparticles give rise to electron-electron collisions with the  corresponding two-particle collision integral,
\begin{align}
I_{\mathrm{ee}}[f_1]
=&-\int_{\mathbf{p}_2}
\int_{\mathbf{p}_3}
\int_{\mathbf{p}_4}
\Gamma_{1234}
\Bigl[
f_1 f_2(1-f_3)(1-f_4)
\nonumber\\
&\hspace{8mm}
-(1-f_1)(1-f_2)f_3 f_4
\Bigr]\;,
\label{eq:ee_collision}
\end{align}
The transition probability $\Gamma_{1234}$ is determined by the effective quasiparticle interaction arising from an onsite multiorbital Hubbard repulsion~\cite{DThuillier_PRL}. Within Fermi's golden rule, it is given by
\begin{align}
\Gamma_{1234}
=&\frac{2\pi}{\hbar}
\left|\mathcal{M}_{1234}\right|^2
\delta(\varepsilon_1+\varepsilon_2-\varepsilon_3-\varepsilon_4)
\nonumber\\
&\times\sum_{\mathbf G}
\delta^{(2)}(\mathbf p_1+\mathbf p_2-\mathbf p_3-\mathbf p_4-\hbar\mathbf G) \;.
\end{align}
Here, $\mathbf G$ denotes a reciprocal lattice vector in units of inverse lattice constant. The effective squared scattering amplitude, including direct and exchange contributions, is given by
\begin{align}
|\mathcal{M}_{1234}|^2
=U^2\left[
|F_{31}F_{42}-F_{41}F_{32}|^2
+2|F_{41}F_{32}|^2
\right].
\end{align}
Here, we adopt a simplified local interaction characterized by a single effective coupling $U=2t_1$~\cite{DThuillier_PRL}. The corresponding squared matrix element is expressed in terms of the orbital-overlap factors $F_{ij}=\langle w_i|w_j\rangle$, as given above. This effective interaction is not intended to represent the complete multiorbital vertex, which would generally involve distinct intraorbital and interorbital interactions, Hund's coupling, and pair-hopping terms. Here, we retain only intraband two-particle scattering processes, for which all four quasiparticle states belong to the same band, $a_1=a_2=a_3=a_4$. Interband two-particle collisions and band-changing scattering processes are neglected. The effective scattering probability includes direct and exchange contributions through the prescribed squared matrix element, with spin summation~\cite{DThuillier_PRL}. Finally, substituting Eq.~(\ref{eq:linear_distribution}) into the collision integrals and retaining terms linear in $\phi$ yields a linearized Boltzmann equation,
\begin{equation}
\mathcal{D}(\mathbf{p})= \hat{\mathcal{L}}\phi(\vec{p})\;,
\label{eq:linear_BTE}
\end{equation}
where $\mathcal{D}(\mathbf{p})$ represents the driving term associated with the external fields, and $\hat{\mathcal{L}}=\hat{\mathcal{L}}_{\mathrm{imp}}+ \hat{\mathcal{L}}_{\mathrm{ee}}$ is the corresponding full linearized collision operator~\cite{buhmann2013unconventional,DThuillier_PRL}.

\begin{figure}[!t]
    \centering
    \includegraphics[width=1.0\linewidth]{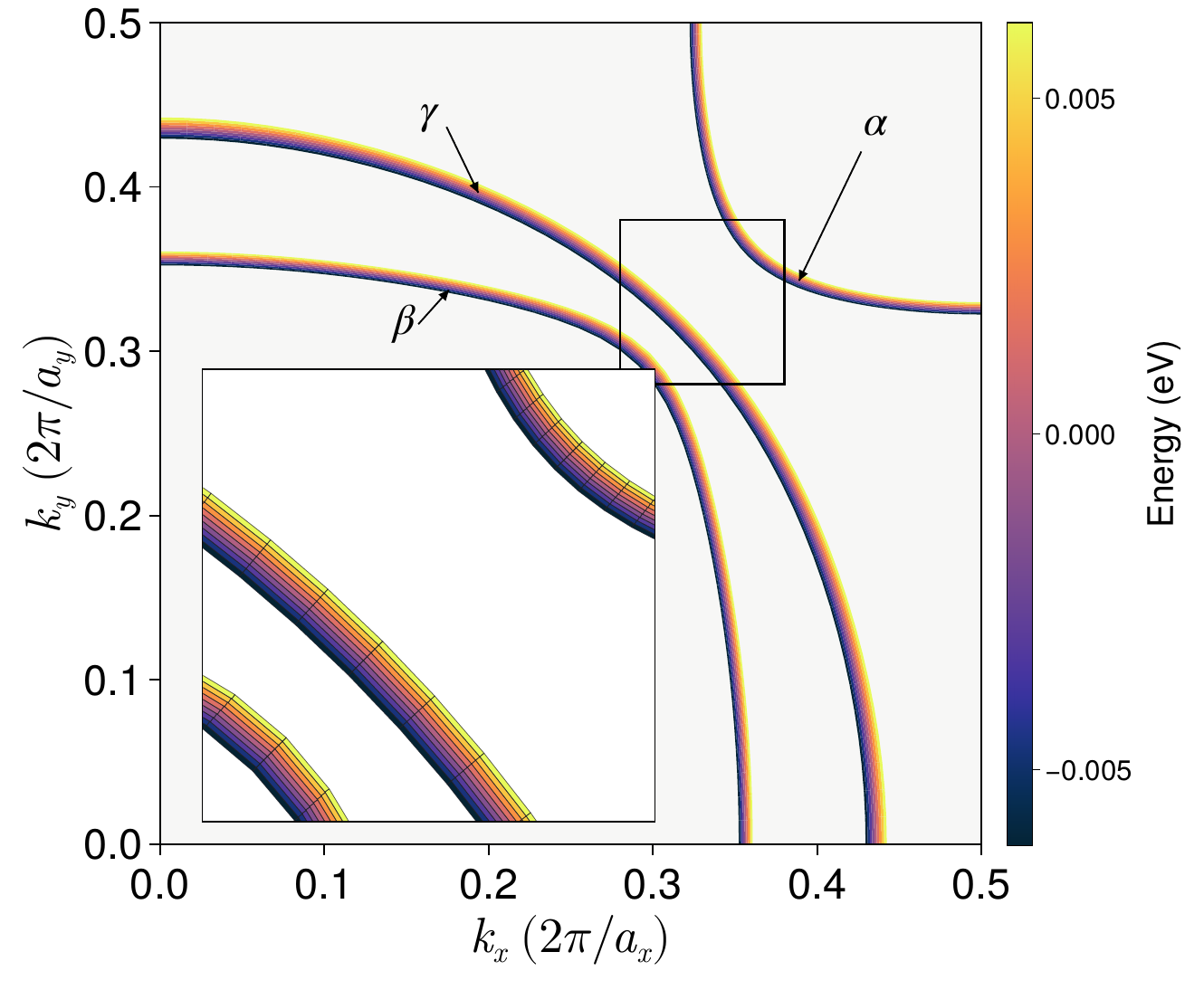}
    \caption{\textbf{Fermi-surface-adapted momentum-space discretization:} The momentum space in the vicinity of the $\alpha$, $\beta$, and $\gamma$ Fermi-surface sheets is divided into discrete patches for the numerical evaluation of the collision integrals. The radial discretization divides the region around each Fermi surface into constant-energy layers within the range $\mu-10k_BT$ and $\mu+10k_BT$, while the angular discretization subdivides each layer along the Fermi-surface contour. The color scale represents the quasiparticle energy measured relative to the chemical potential, $\varepsilon_{\mathbf{k}}^m-\mu$. The inset shows an enlarged region of the mesh, highlighting the individual momentum-space patches. Each patch is represented by a characteristic momentum and an associated integration weight, allowing the continuous collision integrals to be evaluated as discrete sums.}
   \label{fig:FS_discretization}
\end{figure}

\section{Results}
\label{sec:results}

We study the transport properties of the system by numerically solving the Boltzmann equation within the relaxation-time approximation (RTA) and beyond the RTA. Within the RTA, the transport coefficients are calculated by directly evaluating the transport integrals in momentum space. To ensure sufficient accuracy, particularly in the low-temperature regime, we use a \(5000\times5000\) momentum-space grid. Beyond the RTA, we employ a multiband Fermi-surface (FS) discretization scheme~\cite{buhmann2013unconventional,FHerman_PhysRevB.99.184107,DThuillier_PRL}. In this approach, only the active regions of the Brillouin zone, where \(f_0(1-f_0)\) is finite, are considered, as illustrated in Fig.~\ref{fig:FS_discretization}. The number of FS patches can be chosen independently of temperature~\cite{buhmann2013unconventional}. Special care is taken near the saddle points of the Brillouin zone, where the band velocity becomes small and the energy contours vary rapidly, potentially leading to numerical instabilities. We therefore use a sufficiently large number of patches in these regions. The multiband extension of the FS discretization scheme~\cite{DThuillier_PRL} allows us to study the thermoelectric response of Sr$_2$RuO$_4$. Specifically, we use 25 radial patches and 160 angular patches for each band. The numerical evaluation of the collision integrals follows the FS-adapted discretization~\cite{LudwigJl,buhmann2013unconventional,DThuillier_PRL}; further details of the numerical implementation and the treatment of conservation constraints can be found in these references. We have also examined the dependence of the transport coefficients on the discretization resolution. At lower resolutions, the thermopower exhibits small numerical fluctuations, which are progressively suppressed upon refining the discretization. The qualitative behaviour remains unchanged, including the negative enhancement of the thermopower and its temperature-driven sign reversal. Thus, the main conclusions are robust against the discretization within the range of resolutions examined.

We focus on the thermopower (Seebeck coefficient), which relates the thermal gradient to the electric field under open-circuit conditions. Previous Boltzmann transport studies of Sr$_2$RuO$_4$ near the Lifshitz transition have investigated anomalous electrical and thermal transport, including deviations from Fermi-liquid resistivity and violations of the Wiedemann–Franz law~\cite{StangierPhysRevB.105.115113,FHerman_PhysRevB.99.184107}. In particular, a momentum-resolved Boltzmann approach has been used to examine transport in the vicinity of the van Hove singularity (VHS)~\cite{FHerman_PhysRevB.99.184107}. More recently, the negative thermopower observed in electron-doped Sr$_2$RuO$_4$~\cite{Nishinakayama_PhysRevResearch.6.023222} was interpreted as evidence of asymmetric inelastic scattering beyond a conventional elastic-scattering description~\cite{AGeroges_PhysRevResearch.3.043132}. Building on these studies, we systematically investigate the thermopower using a multiband model under uniaxial and out-of-plane strain. By comparing constant and energy-dependent relaxation-time approximations with the full energy-dependent impurity collision operator within the intraband approximation, we examine how scattering and Fermi-surface geometry influence the thermopower near the Lifshitz transition. Throughout the following sections, we denote the constant and energy-dependent relaxation-time approximations by cRTA and kRTA, respectively, where the momentum dependence in kRTA arises solely through the energy band dispersion, $\tau^m(\mathbf{k})=\tau(\epsilon^m(\mathbf{k}))$, without explicit scattering anisotropy along constant-energy contours. We use Beyond-RTA to refer to the solution of the full linearized Boltzmann transport equation beyond the relaxation-time approximation.

\subsection{Impurity scattering within relaxation-time approximation (non-interacting)}
We first consider the relaxation-time approximation (RTA), comparing a constant relaxation time with an energy-dependent relaxation time arising from elastic impurity scattering. We employ this DOS-dependent lifetime as a simplified RTA approximation, while retaining the band- and energy-dependent scattering processes in the full collision-operator treatment. 

\begin{figure}[t]
    \centering    
    \includegraphics[width=0.995\linewidth]{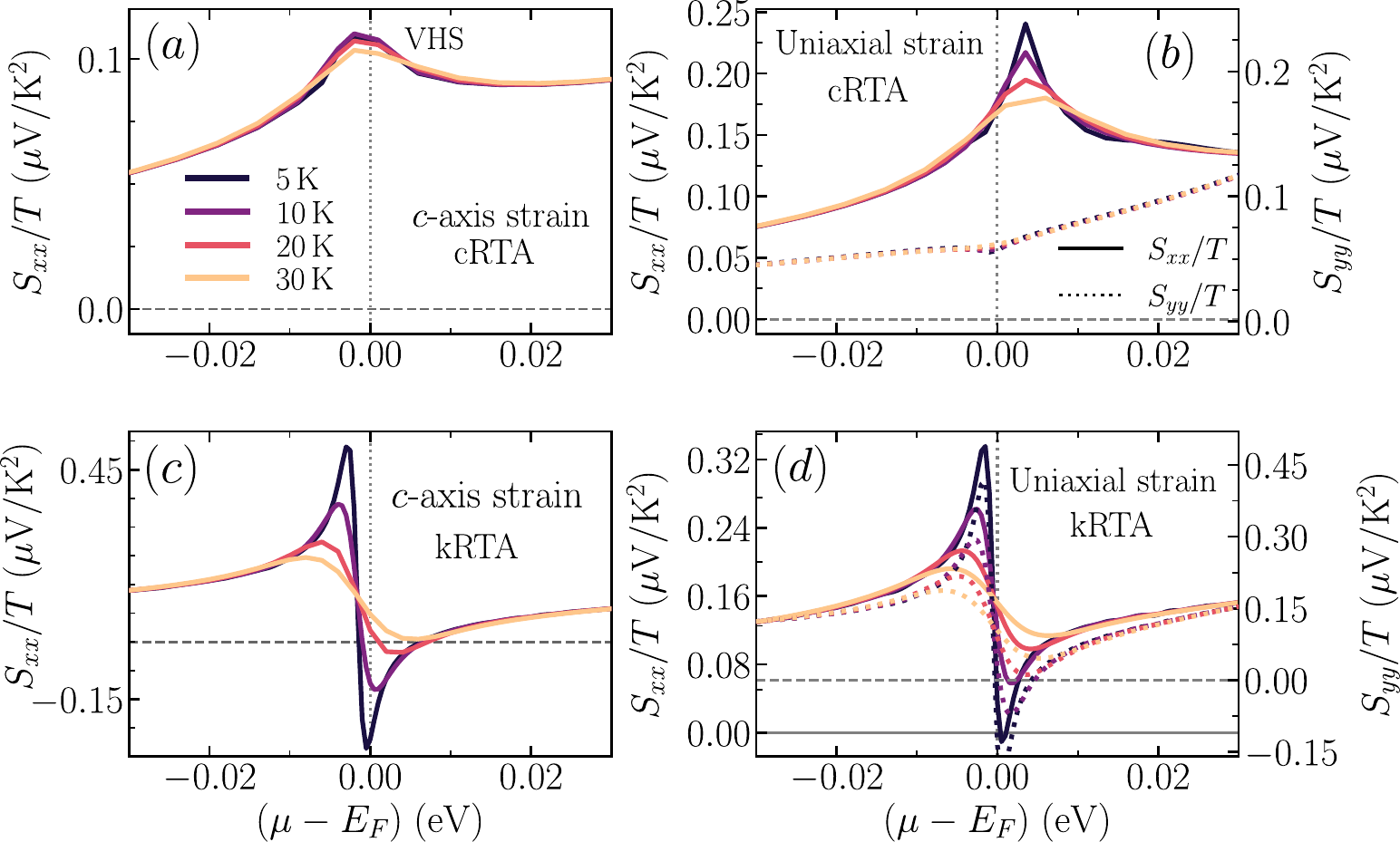}
    \caption{\textbf{Strain-dependent thermopower within the RTA:}  Panels (a) and (c) show $S_{xx}/T$ as a function of $\mu$ under $c$-axis strain ($\varepsilon_{zz}=-2.5\%$). Panels (b) and (d) correspond to uniaxial strain ($\varepsilon_{xx}=0.53\%$), with the left and right vertical axes representing $S_{xx}/T$ and $S_{yy}/T$, respectively. Panels (a) and (b) show the results obtained using a constant relaxation time, whereas panels (c) and (d) employ an energy-dependent relaxation time. The vertical dotted lines mark the $\mu$ corresponding to the $\gamma$-band VHS. While the constant-$\tau$ limit produces weak positive features near the VHS, the DOS-dependent relaxation time leads to a pronounced enhancement of the thermopower and a temperature-driven sign reversal. For the uniaxial case, the thermoelectric response is anisotropic as $S_{yy}$ (dotted line) exhibits a negative enhancement while $S_{xx}$ (solid line) exhibits a relatively weak negative value near VHS at $T=5$ K. }
    \label{fig:Fig_Seebeck_RTA}
\end{figure}
\begin{figure}[!t]
    \centering    
    \includegraphics[width=0.99\linewidth]{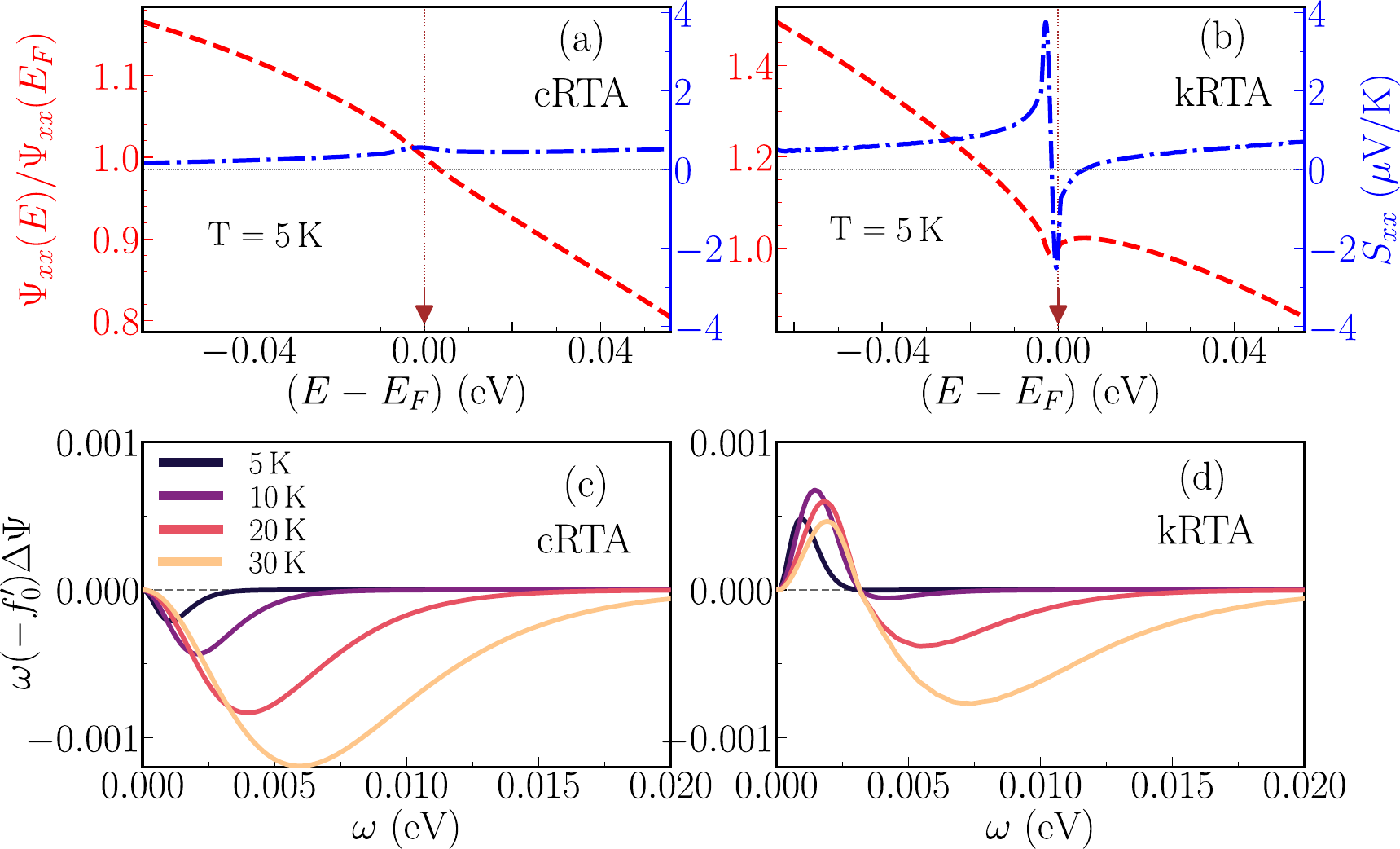}
    \caption{\textbf{Transport weight and thermopower within the Mott approximation:} Normalized distribution $\Psi_{xx}(\varepsilon)/\Psi_{xx}(E_F)$ [Eq.~\eqref{eq:Sigmaxx_RTA}] (red dash-dotted line, left axis)  and the corresponding $S_{xx}$ evaluated using the Mott formula (blue dashed line, right axis) at $T=5$ K [(a) and (b)] under $c$-axis strain. Panel (a) corresponds to a constant RTA, whereas panel (b) employs $\tau_{\mathbf{k}}\propto 1/\rho(\varepsilon_{\mathbf{k}})$. The vertical dotted lines indicate the VHS. Panels (c) and (d) show the energy-resolved particle--hole (PH) asymmetry of the distribution, $\mathcal{W}(\omega,T)=\omega[-f_0'(\omega)]\Delta\Psi(\omega)$, for the constant-$\tau$ and energy-dependent-$\tau$ limits for the $c$-axis case ($\varepsilon_{zz}=-2.5\%$). Here, $\omega$ is measured relative to $\mu=E_F$ . The energy-dependent-$\tau$ limit produces a pronounced variation of the $\mathcal{W}(\omega,T)$ near the VHS and enhances the PH asymmetry contributing to the thermopower.}
    \label{fig:Fig_Mott_asymmetry_RTA}
\end{figure}

In the linear-response regime, the electrical and thermal currents are related to the electric field ($\vec{E}$) and temperature gradient ($\nabla T$) through
\begin{align}
\begin{pmatrix}
\mathbf j_e\\
\mathbf j_{\mathrm{th}}
\end{pmatrix}
=
\begin{pmatrix}
\hat K_{11}&\hat K_{12}\\
\hat K_{21}&\hat K_{22}
\end{pmatrix}
\begin{pmatrix}
\mathbf E\\
-\nabla T
\end{pmatrix}\;.
\end{align}
Under open-circuit conditions, \(\mathbf j_e=0\), the thermopower tensor is \(\hat S=\hat K_{11}^{-1}\hat K_{12}\). For a diagonal longitudinal response, thermopower becomes $S_{xx}=-L_{xx}^{(1)}/(eTL_{xx}^{(0)})$. The transport moments, $L_{ij}^{(n)}$ are defined as
\begin{align}
L_{ij}^{(n)}
&= \beta\sum_a\int_{\mathbf p}\frac{d^2p}{(2\pi\hbar)^2}
v_i^a(\mathbf p)
f^a_0(\vec{p})[1-f^a_0(\vec{p})]\nonumber \\
&\times\left[
\mathcal L^{-1}
\left(
v_j^a(\mathbf p)(\varepsilon_{\mathbf p}^a-\mu)^n
\right)
\right]_a\;.
\label{eq:Transport_moment}
\end{align}
Here, the full linearized collision operator \(\mathcal L\) satisfies
\begin{align}
e\,\beta\mathbf E\cdot\mathbf v_a(\mathbf p)
-k_B\beta^2(\varepsilon_{\mathbf p}^a-\mu)
\nabla T\cdot\mathbf v_a(\mathbf p)=\mathcal L\phi_a(\mathbf p)\;,
\end{align}
where the LHS in the above equation refer to the driving term $D(\vec{p})$ associated with the thermoelectric response. The nonequilibrium distribution defined by
\(f^a(\vec{p})\approx f^a_0(\vec{p})+f^a_0(\mathbf{p}) [1-f^a_0(\mathbf{p})]\phi_{a}(\vec{p})\).
In the RTA limit, the collision operator reduces to
\(\mathcal L_{a\mathbf p,b\mathbf p'}=
\delta_{ab}\delta_{\mathbf p,\mathbf p'}/\tau_a(\mathbf p)\).

Figure~\ref{fig:Fig_Seebeck_RTA} shows the ratio $S/T$ calculated within RTA for $c$-axis strain (left panels) and uniaxial strain (right panels). For cRTA [Figs.~\ref{fig:Fig_Seebeck_RTA}(a) and (b)], the thermopower remains positive throughout the investigated range of chemical potential. A qualitatively different behavior emerges when the energy dependence of impurity scattering is included. In this case, the thermopower becomes negative over a finite range of chemical potential near the Lifshitz transition, exhibiting two zero crossings as a function of $\mu$ at $T=5$ and $10$ K. For $c$-axis strain, the temperature dependence of the thermopower at $\mu=E_F$, indicated by the vertical dotted line in Fig.~\ref{fig:Fig_Seebeck_RTA}(c), also reveals a temperature-driven sign reversal. Under uniaxial strain [Fig.~\ref{fig:Fig_Seebeck_RTA}(d)] ($\varepsilon_{xx}=0.53\%$), the $\gamma$-band undergoes a Lifshitz transition as the saddle-point energy crosses the chemical potential [Fig.~\ref{fig:FS_strain}(b) and (c)]. However, the resulting thermoelectric response is anisotropic: while $S_{yy}$ exhibits a pronounced sign reversal near the van Hove singularity (VHS), $S_{xx}$ does not show a corresponding zero crossing for either constant or energy-dependent impurity scattering [Fig.~\ref{fig:Fig_Seebeck_RTA}(b) and (d)]. These results demonstrate that the thermopower sign reversal is sensitive to both the transport direction and the energy dependence of impurity scattering, and can arise within the RTA limit.

These results indicate that the sign reversal of the thermopower cannot be inferred solely from the evolution of the Fermi-surface topology across the Lifshitz transition. In particular, although the VHS is present in both RTA calculations, a sign reversal occurs only when the energy dependence of the relaxation time is included. The origin of this difference can be understood from the Mott relation, obtained from the low-temperature expansion of the Seebeck coefficient,
\begin{align}
    S_{ii}^{\mathrm{Mott}}
    =-\frac{\pi^2}{3}\frac{k_{\mathrm B}^2T}{e}
    \left.
    \frac{d\ln\Psi_{ii}(\varepsilon)}
    {d\varepsilon}
    \right|_{\varepsilon=\mu}\;,
\end{align}
where the \textit{transport distribution function} is
\begin{align}
\Psi_{ii}(\varepsilon)
=
e^2\sum_a
\int\frac{d^2p}{(2\pi\hbar)^2}
\tau^a(\mathbf p)
\left[v_i^a(\mathbf p)\right]^2
\delta\left(\varepsilon-\varepsilon_{\mathbf p}^a\right),
    \label{eq:Sigmaxx_RTA}
\end{align}
and $a$ denotes the band index. The sign and magnitude of the thermopower are therefore governed by the particle-hole asymmetry of the transport distribution within the thermal window around the chemical potential, rather than by the density of states or Fermi-surface topology alone.
This distinction is illustrated in Fig.~\ref{fig:Fig_Mott_asymmetry_RTA}(a) and (b). For a constant relaxation time (see Fig.~\ref{fig:Fig_Mott_asymmetry_RTA}(a)), $\Psi(\varepsilon)$ does not develop a local extremum at the VHS; instead, it exhibits primarily a change in curvature. Consequently, its first derivative does not undergo the pronounced sign change required to produce a thermopower sign reversal, resulting only in a weak feature in $S$ near the VHS. In contrast, for the energy-dependent relaxation time (see Fig.~\ref{fig:Fig_Mott_asymmetry_RTA}(b)), $\Psi(\varepsilon)$ develops a kink-like local minimum near $\mu\simeq E_F$ . As the chemical potential is swept through this minimum, $d\Psi/d\varepsilon$ changes sign, leading through the Mott relation to the sharp positive peak followed by a negative dip in the thermopower around the VHS. 

We can further analyze the temperature-driven sign reversal at the Lifshitz transition [see fig.~\ref{fig:Fig_Seebeck_RTA} (c) for $c$-axis strain at $\mu=E_F$] by examining the particle-hole asymmetry of the energy-resolved
transport response. To explain this, we write the first order transport given by Eq.~\eqref{eq:Transport_moment} as follows:
\begin{align}
    L_{xx}^{(1)}(T)
    =
    \int_0^\infty d\omega\,
    \omega
    \left(-\frac{\partial f_0(\omega)}{\partial\omega}\right)
    \Delta\Psi_{xx}(\omega,T) \;,
    \label{eq:L1_asymmetry}
\end{align}
where in the above expression, $\omega$ represents the energy measured relative to the chemical potential ($\mu=E_F$) and $\Delta \Psi_{xx}(\omega,T)\equiv \Psi_{xx}(\omega,T)-\Psi_{xx}(-\omega,T)$. The energy-resolved longitudinal transport distribution $\Psi_{xx}$ within the RTA limit is given by Eq.~\eqref{eq:Sigmaxx_RTA}. Equation~(\ref{eq:L1_asymmetry}) explicitly demonstrates that the thermoelectric response is governed by the particle-hole asymmetry of the transport distribution.
A positive (negative) $\Delta\Psi_{xx}$ contributes negatively (positively) to the Seebeck coefficient. In Figure~\ref{fig:Fig_Mott_asymmetry_RTA}(c) and (d), we plot the weighted distribution function $\mathcal{W}(\omega,T)=-\omega f^{'}_0(\omega)\Delta\Psi_{xx}(\omega,T)$ at the VHS for the $c$-axis strained configuration.  Within constant RTA [Fig.~\ref{fig:Fig_Mott_asymmetry_RTA}(c)], the transport asymmetry remains negative throughout the energy interval considered, indicating that hole-like contributions dominate the thermoelectric response. In contrast, incorporating energy-dependent impurity scattering produces a positive asymmetry at low energies [Fig.~\ref{fig:Fig_Mott_asymmetry_RTA} (d)], which changes sign at higher energies with a small negative asymmetry at low temperatures. This leads to an overall negative thermopower for lower values of $T$ [Fig.~\ref{fig:Fig_Seebeck_RTA} (c)]. On the other hand, at higher temperatures, the negative contribution at higher energies becomes pronounced and turns the thermopower positive. Thus, the Lifshitz transition provides the underlying electronic-structure reconstruction, while the energy dependence of the scattering time reshapes the transport distribution in a manner that enables the observed sign reversal.

\begin{figure*}[!t]
    \centering    
    \includegraphics[width=0.96\linewidth]{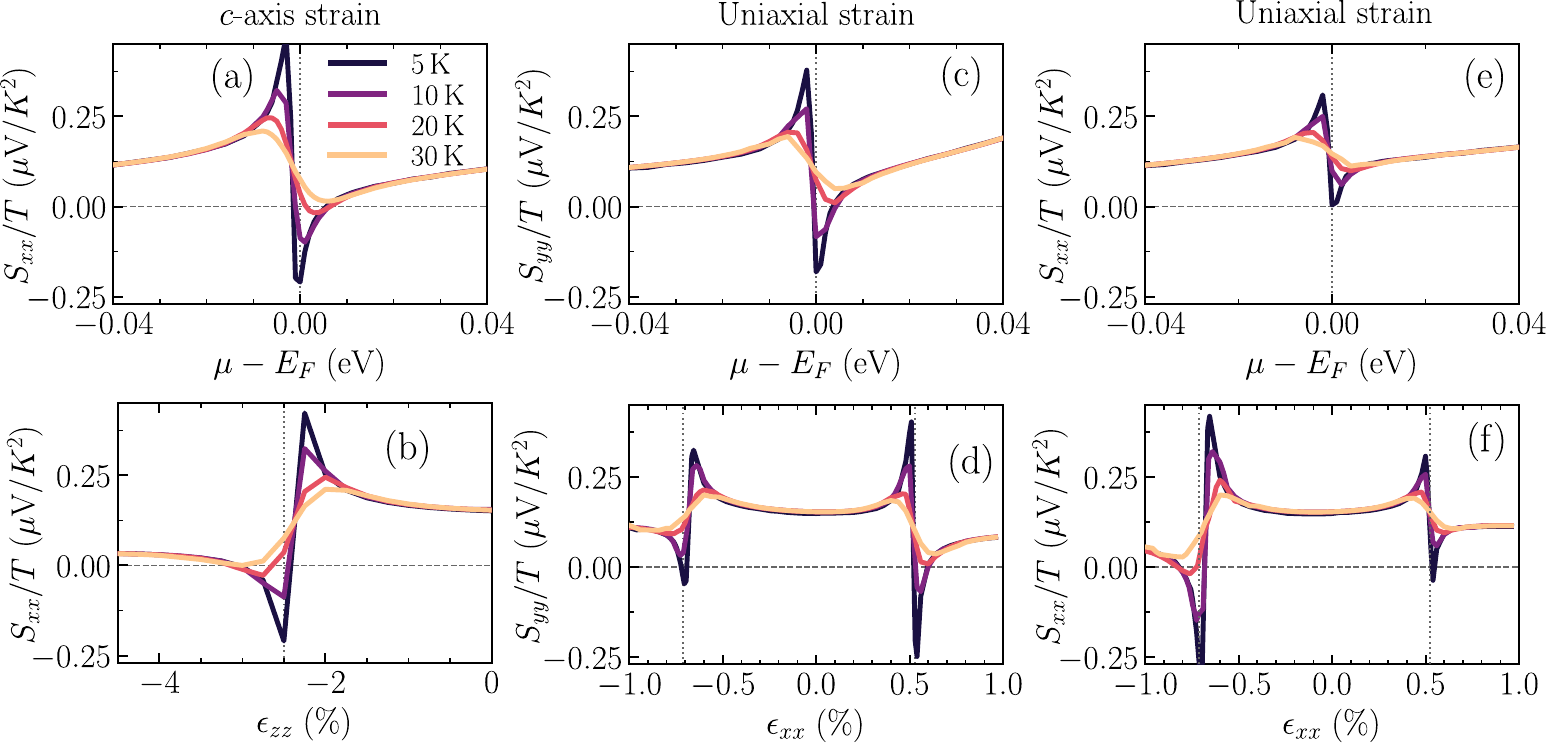}
    \caption{\textbf{Thermopower beyond the RTA limit:} Panels (a) and (b) show the chemical-potential dependence of $S_{xx}/T$ for the $c$-axis-strained system and the strain dependence of $S_{xx}/T$ at fixed chemical potential $\mu=E_F$, respectively, with $\varepsilon_{zz}=-2.5\%$ held fixed in (a). Panels (c) and (d) show the corresponding chemical-potential and strain dependences of $S_{yy}/T$ under uniaxial strain, while panels (e) and (f) display the corresponding responses of $S_{xx}/T$. In particular, $\varepsilon_{xx}=0.53\%$ is fixed in (c) and (e), whereas the chemical potential is fixed at $E_F$ in (d) and (f). The vertical dotted lines indicate the chemical potentials or strain values at which the $\gamma$-band VHS cross the Fermi level, leading to changes in the Fermi-surface topology.
    }
    \label{fig:Fig_Seebeck_BRTA_impurity}
\end{figure*}

\subsection{Impurity scattering beyond relaxation time approximation (non-interacting)}
Next, we investigate the thermoelectric response beyond RTA by solving the linearized Boltzmann equation with full energy-dependent impurity collision operator within the intraband approximation. We first consider the non-interacting system in presence of elastic impurity scattering only. The resulting thermopower for the $c$-axis and uniaxial strains is displayed in Fig.~\ref{fig:Fig_Seebeck_BRTA_impurity}. In the upper panels [Fig.~\ref{fig:Fig_Seebeck_BRTA_impurity}(a), (c) and (e)], we plot the thermopower as a function of chemical potential for the same set of temperatures considered in the RTA analysis. Similar to the energy dependent RTA results, the Seebeck coefficient develops a negative region near the van Hove singularity at lower temperatures, while remaining positive at higher temperatures. Consequently, the thermopower at the VHS shows a temperature-driven sign reversal for both strain geometries. The lower panels [Fig.~\ref{fig:Fig_Seebeck_BRTA_impurity} (b), (d) and (f)] show the corresponding strain dependence of the thermopower. As discussed in Sec.II, these strain dependent calculations are performed at fixed chemical potential ($\mu=E_F$) to isolate the influence of Fermi surface reconstruction on transport properties [see Fig.~\ref{fig:Fig_Seebeck_BRTA_impurity} (b)]. For the $c$-axis strain, away from the critical strain $\varepsilon^{\text{VH}}_{zz}=- 2.5\,\%$ (i.e. at very small and large strains), the thermopower remains predominantly positive depicted in Fig.~\ref{fig:Fig_Seebeck_BRTA_impurity} (b). In the vicinity of the Lifshitz transition, $S$ becomes negative at low temperatures before turning positive at larger $|\varepsilon_{zz}|$. This behavior coincides with the pronounced reconstruction of the electrical transport near the critical strain. A qualitatively different strain dependence is obtained under in-plane uniaxial strain [Fig.~\ref{fig:Fig_Seebeck_BRTA_impurity}(d) and (f)]. Here, the breaking of $C_4$ symmetry leads to a pronounced asymmetry between positive and negative $\varepsilon_{xx}$. The $\gamma$ sheet undergoes a Lifshitz transition at $\varepsilon_{xx}=0.53\,\%$ for $\varepsilon_{xx}>0$ and at $\varepsilon_{xx}=-0.71\,\%$ for $\varepsilon_{xx}<0$. On the positive side, the thermopower shows a sharp change from positive to negative values near the Lifshitz transition presented in Fig.~\ref{fig:Fig_Seebeck_BRTA_impurity} (d) and (f). Away from the critical strain, the thermopower again becomes positive. Despite the different strain dependence in the two geometries, a common feature is the emergence of a negative low-temperature thermopower near the Lifshitz transition and its subsequent sign reversal with increasing temperature. 

\begin{figure*}[t]
    \centering
    \includegraphics[width=0.9\linewidth]{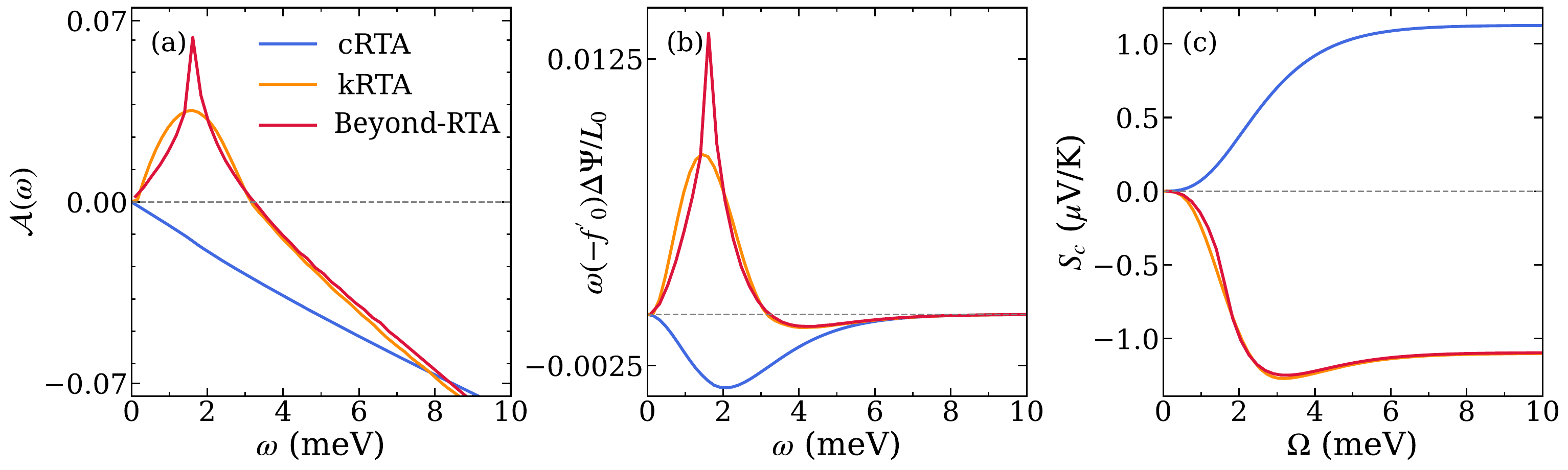}
    \caption{\textbf{Energy-resolved thermoelectric response near the Lifshitz transition:} Calculations are performed near the VHS at $T=10$ K, $\mu=-16$ meV under $c$-axis strain ($\varepsilon_{zz}=-2.5\%$). Results are compared for three approximations: cRTA (blue), kRTA (orange), and the full linearized Boltzmann transport equation (Beyond-RTA, red). (a) Normalized particle-hole (PH) asymmetry of the longitudinal transport distribution, $\mathcal{A}(\omega)$ [Eq.~\eqref{eq:normalized_asymmetry}], where $\omega$ is measured relative to the Fermi energy $E_F$. (b) Thermoelectric weight, $\mathcal{W}(\omega,T)=\omega[-f'(\omega)]\Delta\Psi(\omega)$, normalized by the longitudinal transport coefficient $L_0$. (c) Cumulative Seebeck coefficient $S_{\mathrm{c}}(\Omega,T)$ [Eq.~\eqref{eq:cumulative_Seebeck}].}
    \label{fig:Fig_Transport_Asymmetry}
\end{figure*}

We further examine the particle-hole asymmetry of the energy-resolved transport response in the beyond RTA treatment by introducing the normalized transport asymmetry,
\begin{align}
    \mathcal{A}(\omega,T)
    =
    \frac{\Delta\Psi_{xx}(\omega,T)}
    {\Psi_{xx}(0,T)}\;,
    \label{eq:normalized_asymmetry}
\end{align}
where $\Delta\Psi_{xx}(\omega,T)=\Psi_{xx}(\omega,T)-\Psi_{xx}(-\omega,T)$. Figure~\ref{fig:Fig_Transport_Asymmetry}(a) compares $\mathcal{A}(\omega,T)$ at $T=10$ K for the constant relaxation-time approximation (cRTA), the energy-dependent relaxation-time approximation (kRTA), and the full Boltzmann transport equation (BTE) with elastic impurity scattering. All three calculations employ the same underlying band structure and chemical potential. For the beyond RTA calculation, the energy-resolved transport distribution is obtained by resolving the longitudinal electrical response into contributions from individual quasiparticle energies,
\begin{align}
\Psi_{xx}^{\mathrm{BTE}}(\omega,T)
=
\sum_i dV_i\,\widetilde v_{ix}\Lambda_{ix}(T)
\delta(\omega-\xi_i)\;,
\label{eq:Phi_BTE}
\end{align}
where $dV_i$ is the momentum-space integration weight of patch $i$, $\xi_i=\varepsilon_i-\mu$, and $\Lambda_x$ satisfies $\hat{\mathcal L}_{\mathrm{imp}}\Lambda_x=\widetilde v_x$. The projected velocity $\widetilde v_x$ removes the conserved particle-number mode. Numerically, the distribution is constructed by summing the contributions from momentum patches at each discretized energy. Unlike the RTA, the response $\Lambda_{ix}$ incorporates the coupling between different momentum states through the full impurity collision operator. To identify the energy range contributing to the thermopower, we define the normalized thermoelectric weight,
\begin{equation}
    \mathcal{W}(\omega,T)
    =
    \frac{\omega}{L_{xx}^{(0)}(T)}
    \left(-\frac{\partial f_0}{\partial\omega}\right)
    \Delta\Psi_{xx}(\omega,T)\;.
    \label{eq:thermal_weight}
\end{equation}
The corresponding cumulative Seebeck coefficient is
\begin{equation}
    S_{\mathrm{c}}(\Omega,T)
    =
    -\frac{1}{eT}
    \int_0^\Omega d\omega\,
    \mathcal{W}(\omega,T)\;,
    \label{eq:cumulative_Seebeck}
\end{equation}
which approaches the total Seebeck coefficient as $\Omega\rightarrow\infty$. The cumulative Seebeck coefficient quantifies the net thermopower from states within an energy window $|\omega-\mu|\leq \Omega$, thereby identifying the characteristic energy scales responsible for its sign and magnitude, as well as the compensation between positive and negative contributions at different energies.

Figure~\ref{fig:Fig_Transport_Asymmetry}(b) shows the thermally weighted transport asymmetry at $T=10$ K. For cRTA, the negative thermoelectric weight produces a positive contribution to the Seebeck coefficient. In contrast, both kRTA and the beyond RTA calculation exhibit positive thermoelectric weight at low energies, giving rise to negative thermopower. The positive contribution is considerably stronger in the beyond RTA calculation, particularly around $\omega\sim1$--$2$ meV, corresponding to energies within a few $k_BT$ of the chemical potential. The cumulative Seebeck coefficient in Fig.~\ref{fig:Fig_Transport_Asymmetry}(c) provides a direct measure of these contributions. While cRTA yields a positive thermopower, both kRTA and the beyond RTA accumulate negative contributions predominantly within the first few meV. At higher energies, the transport asymmetry changes sign, leading to a partial compensation of the negative low-energy contribution. Consequently, the negative enhancement of the total thermopower reflects the integrated particle--hole asymmetry over the thermal window rather than the maximum asymmetry at a particular energy. These results establish that an energy-dependent relaxation time is sufficient to reverse the sign of the thermopower by modifying the relative transport contributions of states above and below the chemical potential. Thus, the enhanced negative thermopower can arise within an elastic-scattering framework, in contrast to a particle--hole-asymmetric inelastic scattering rate considered in previous study~\cite{Nishinakayama_PhysRevResearch.6.023222}.

\subsection{Beyond relaxation time approximation: Impurity + electron--electron scatterings}
Next, we investigate the thermoelectric response by incorporating electron--electron scattering into the BTE. We also account for electron--electron normal and Umklapp processes, in which crystal momentum is conserved modulo a reciprocal lattice vector $\mathbf{G}$ in units of inverse lattice constants with $k_x,k_y\in (-\pi,\pi]$~\cite{JBuhmann_PhysRevB.88.245128}. Since all momenta participating in a scattering process lie within the first Brillouin zone, the allowed reciprocal lattice vectors are given by $\mathbf{G}=2\pi(n_x,n_y)$, where $n_x,n_y \in \{-1,0,1\}$. Hence, the vectors $\mathbf{G}=(0,2\pi)$, $(2\pi,0)$, and $(2\pi,2\pi)$, together with their sign-related counterparts exhaust all kinematically available Umklapp processes. 

\begin{figure}[!t]
    \centering
    \includegraphics[width=0.99\linewidth]{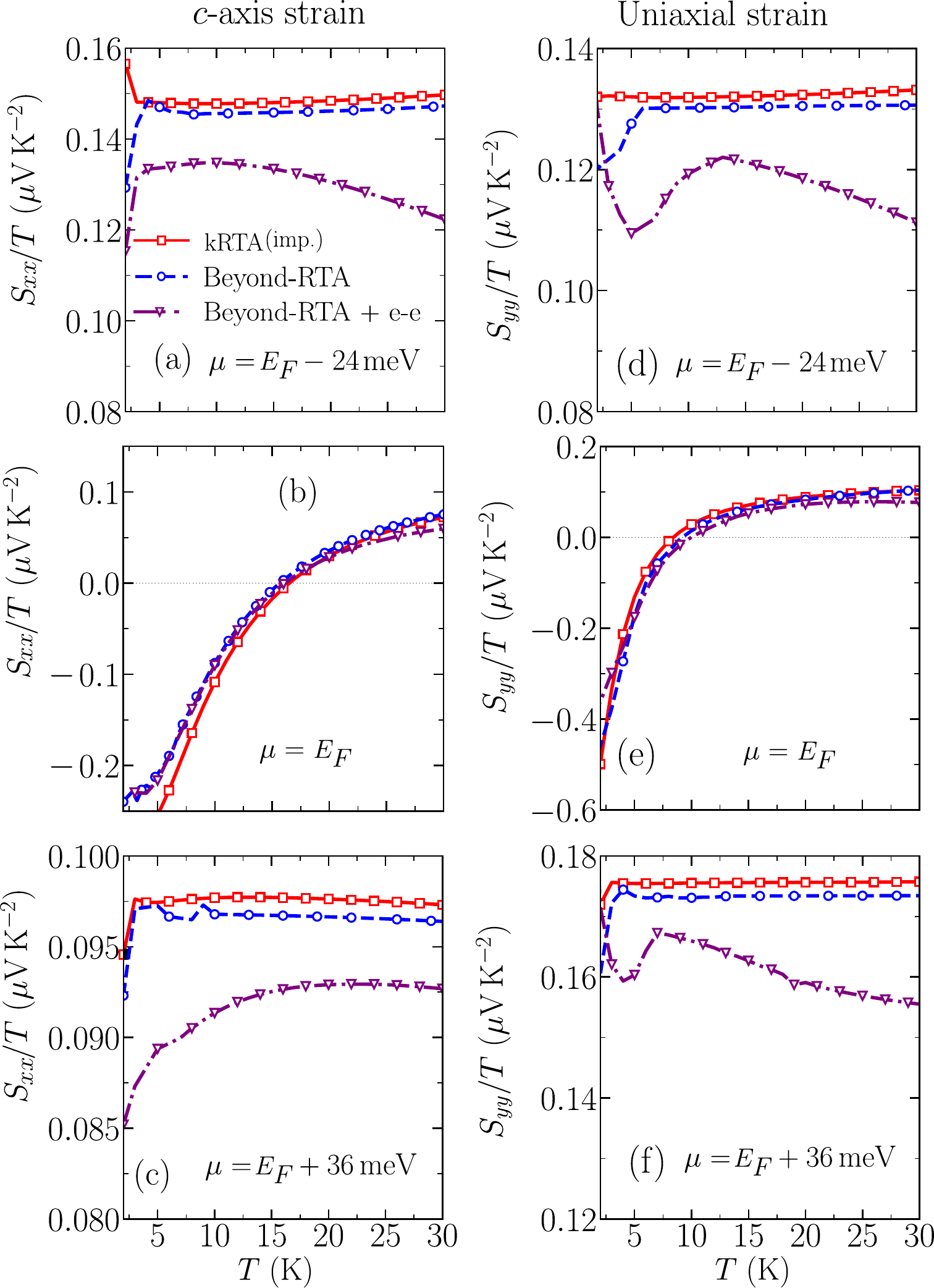}
    \caption{\textbf{Temperature dependence of thermopower near the VHS for c-axis and uniaxial strains:} The temperature dependence of $S/T$ for (a) and (d) $\mu=E_F-24~\mathrm{meV}$, (b) and (e) $\mu=E_F$, and (c) and (f) $\mu=E_F+36~\mathrm{meV}$, for $c$-axis and uniaxial strain, respectively. Here, $\mu=E_F$ corresponds to the VHS. Away from the VHS [panels (a), (c), (d), and (f)], $S/T$ remains positive and exhibits only a weak temperature dependence. In contrast, near the VHS [panels (b) and (e)], $S_{xx}/T$ and $S_{yy}/T$ change sign from negative to positive for $c$-axis and uniaxial strain respectively with increasing temperature in all the three cases. }
    \label{fig:Cstrain_BTE_Tscan}
\end{figure}

In Fig.~\ref{fig:Cstrain_BTE_Tscan}, we plot the ratio $S_{xx}/T$ as a function of temperature for three values of $\mu$: $\mu=E_F-24~ \mathrm{meV}$(a), $\mu=E_F$ (b), and $\mu=E_F+36~ \mathrm{meV}$ (c) at the critical $c$-axis strain $\varepsilon^{VH}_{zz}=-2.5\%$. We plot the results of calculating $S_{xx}/T$ within RTA and solving the full BTE in the beyond RTA limit by including impurity scattering (Beyond-RTA) and electron-electron scattering with impurities (Beyond-RTA + ee). Away from VHS, $S_{xx}/T$ shows a weak temperature dependence, particularly for the impurity only calculations. This behavior is consistent with the linear temperature dependence expected at sufficiently low values of $T$. Including electron--electron (e-e) scattering modifies the magnitude and temperature dependence while preserving the positive sign over the temperature range considered.  In contrast to this, at $E_F$, $S_{xx}/T$ exhibits a pronounced temperature dependence and changes sign upon increasing temperature. Both kRTA and beyond RTA calculations yield a crossing near $T\sim16$ K.  Notably, the sign reversal is already present when only elastic impurity scattering is included, demonstrating that e--e scattering is not essential for its occurrence.

The pronounced variation of thermopower near the VHS can be understood by the rapidly varying particle-hole asymmetry of the transport distribution near the thermal window. In this regime, the conventional low temperature Sommerfeld expansion underlying the Mott formula may become inadequate, even within the quasiparticle picture. Thus the temperature-driven sign reversal by itself does not imply breakdown of a Fermi-liquid picture. The persistence of the qualitative trend already within the impurity-limited kRTA further indicates that the sign reversal is primarily associated with the energy dependence of the underlying electronic structure. Including e--e collisions modifies the magnitude and temperature dependence of the thermopower but does not appreciably shift the temperature at which the sign reversal occurs. These results indicate that the sign reversal is primarily associated with impurity scattering, while e-e scattering provides an additional, interaction-dependent modification of the thermoelectric response. 

For uniaxial strain in Fig.~\ref{fig:Cstrain_BTE_Tscan}, we plot the ratio $S_{yy}/T$ as a function of temperature for three values of $\mu$: $\mu=E_F-24~ \mathrm{meV}$ (d), $\mu=E_F$ (e), and $\mu=E_F+36~ \mathrm{meV}$ (f). Similar to the $c$-axis-strained case, $S_{yy}/T$ remains positive and varies relatively weakly with temperature away from the VHS. At $\mu=E_F$, thermopower exhibits a pronounced temperature dependence and a sign reversal around $T\sim10$ K.

An important feature common to both strain geometries is that the temperature-driven sign reversal is concentrated near the chemical potential corresponding to the Lifshitz transition, while $S/T$ remains positive at the neighboring chemical potentials considered. This behavior bears a close qualitative resemblance to the thermopower measurements on La-doped Sr$_2$RuO$_4$, where negative low-temperature thermopower is observed near the critical La concentration $y_c\simeq0.20$, while the response remains positive at neighboring concentrations~\cite{Nishinakayama_PhysRevResearch.6.023222}. The experimentally observed sign reversal occurs around $T\sim10$ K, comparable to the characteristic temperatures obtained in our calculations. In particular, the uniaxial-strain results exhibit a sign reversal near $10$ K, while the beyond RTA calculations under $c$-axis strain yield a somewhat higher crossing temperature of approximately $16$ K. The calculated negative low-temperature $S/T$ is also comparable in order of magnitude to the experimental response. For instance, at $T\simeq4$ K, the experimental $S/T$ near the critical La concentration is approximately $-0.19\,\mu\mathrm{V/K^2}$, while our beyond RTA calculations with elastic impurity scattering alone yield $S/T\simeq-0.27\,\mu\mathrm{V/K^2}$ and $-0.22\,\mu\mathrm{V/K^2}$ for uniaxial and $c$-axis strain, respectively. The comparable magnitudes indicate that a substantial negative thermopower of the experimentally observed scale can arise from elastic impurity scattering within a conventional quasiparticle framework.

Our calculations provide a complementary perspective on the origin of the anomalous thermopower sign reversal near the Lifshitz transition. In contrast to the simplified elastic-scattering treatment of Ref.~\cite{Nishinakayama_PhysRevResearch.6.023222}, which predicts comparable positive and negative thermopower peaks on opposite sides of the Lifshitz transition, our multiband treatment retains the energy dependence of the impurity scattering rate. A scattering rate that follows the $\gamma$-band density of states suppresses the transport weight of the slow quasiparticles near the saddle points, reverses the particle--hole asymmetry of the transport function within a few $k_BT$ of the chemical potential, and thereby produces a negative thermopower near the Lifshitz transition. These results demonstrate that a pronounced negative thermopower and a temperature-driven sign reversal can emerge within a conventional quasiparticle framework, without invoking an intrinsically particle--hole-asymmetric inelastic scattering rate. Nevertheless, tuning the van Hove singularity through strain in our tight-binding model is not directly equivalent to La substitution, which may also modify disorder and electronic correlations. Therefore, our results provide a qualitative alternative interpretation rather than a quantitative explanation of the experimental observations, and do not rule out the non-Fermi-liquid scattering scenario~\cite{Nishinakayama_PhysRevResearch.6.023222}.

\begin{figure}[t]
    \centering
    \includegraphics[width=0.9\linewidth]{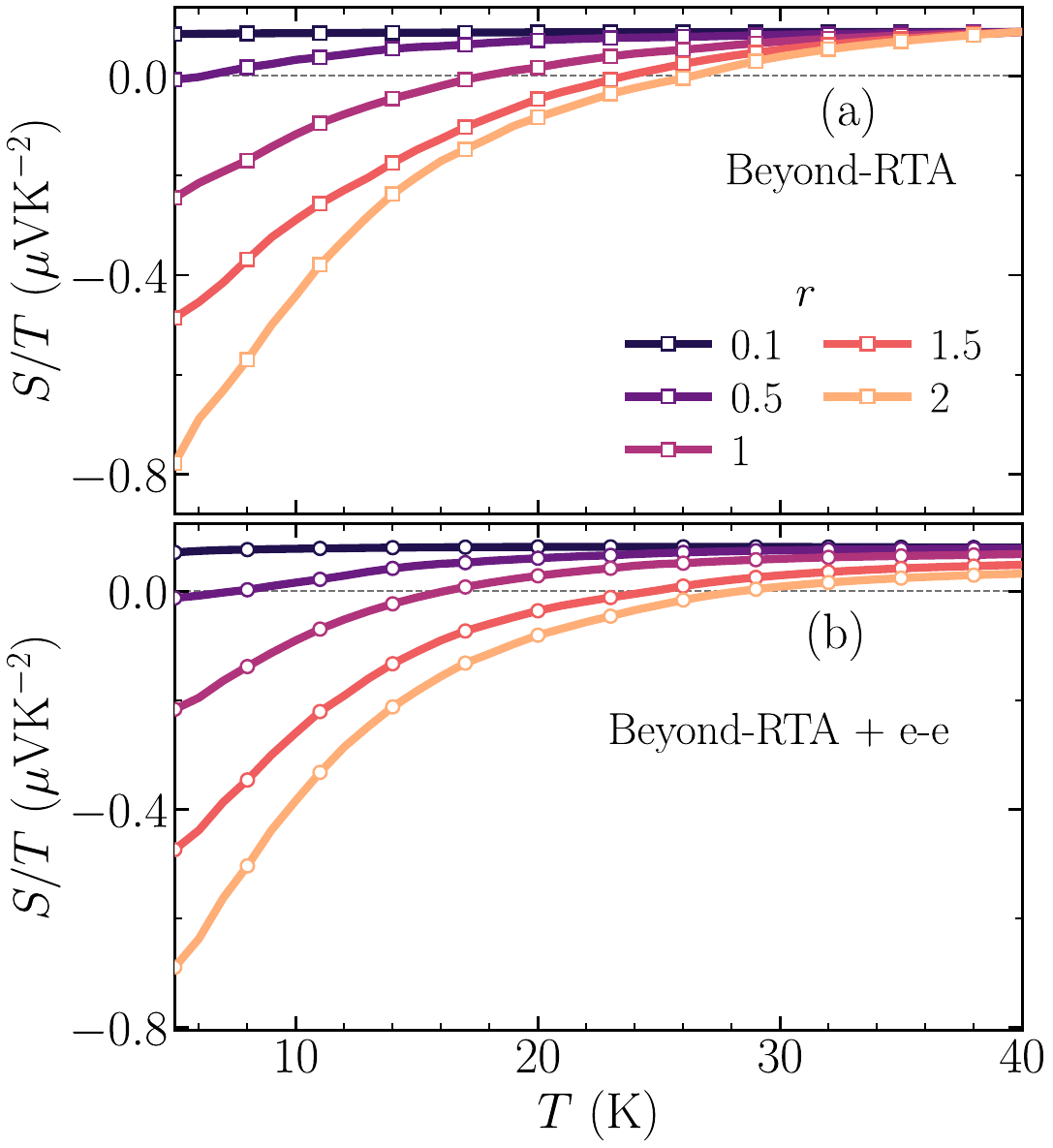}
    \caption{\textbf{Band-dependent impurity scattering strength dependence on thermopower:} $S/T$ for different values of the ratio $r$ calculated at $\mu=E_F$, under $c$-axis strain ($\varepsilon_{zz}=-2.5\%$). The top panel (a) shows the results from the beyond RTA including impurity only scattering, while the bottom panel (b) shows the corresponding results with impurity and electron-electron (e--e) scatterings. For small $r$, $S/T$ exhibits relatively weak $T$ dependence and remains positive. With increasing \(r\), \(S/T\) exhibits a pronounced enhancement on the negative side at low temperatures, gradually increasing with temperature and eventually becoming positive. In the impurity-only case, the curves approach similar values at higher temperatures, whereas the inclusion of e--e scattering preserves a stronger dependence on $r$. }
    \label{fig:thermopower_weighted_scattering}
\end{figure}

Finally, we investigate the influence of orbital-dependent impurity scattering on the thermopower. To account for this, we introduce the ratio $r$ through $V_{\mathrm{imp}}^{\alpha/\beta}=rV_{\mathrm{imp}}^{\gamma}$, while keeping the electron--electron interaction strength identical for all bands. Increasing $r$ therefore enhances the impurity scattering strength in the $\alpha$ and $\beta$ bands relative to the $\gamma$ band. Within the Born approximation, the corresponding scattering probabilities scale as $r^2$. Figure~\ref{fig:thermopower_weighted_scattering} shows the temperature dependence of $S/T$ for different values of $r$ under the $c$-axis strain. For lower values of $r$, $S/T$ exhibits a relatively weak temperature dependence and remains positive. In contrast, increasing $r$ produces a pronounced negative enhancement of $S/T$ in the low-$T$ regime. At higher temperatures, the impurity-only results exhibit a weak dependence on $r$, while including an e--e scattering retains a substantial dependence on $r$ even at elevated temperatures. For $r=1$, the thermopower undergoes a sign reversal at $T\simeq16$ K. A slight reduction of $r$ below unity, corresponding to weaker impurity scattering in the $\alpha$ and $\beta$ bands relative to the $\gamma$ band, brings the sign-reversal temperature closer to the experimentally observed value of $T\simeq10$ K. We emphasize that $r$ is treated as a phenomenological fitting parameter, and the suggested range of $r$ is not independently constrained by microscopic calculations or experimental measurements. This highlights the sensitivity of the thermoelectric response near the VHS to band-dependent impurity scattering and its interplay with e--e collisions.

\section{Conclusion}
\label{sec:Conclusions}
In summary, we have investigated the thermoelectric response of Sr$_2$RuO$_4$ within a three-band tight-binding model using the semiclassical Boltzmann transport framework, accounting for different quasiparticle scattering mechanisms. Our results demonstrate that the temperature-driven sign reversal of the thermopower near the Lifshitz transition can arise naturally from energy-dependent elastic impurity scattering, without requiring non-Fermi-liquid behaviour. The underlying mechanism is the pronounced particle--hole asymmetry of the transport function in the vicinity of the $\gamma$-band van Hove singularity, which leads to competing electron-like and hole-like contributions over the thermally active energy window. We further establish that the thermoelectric response is strongly influenced by band-resolved scattering. In particular, increasing the impurity scattering strength in the $\alpha/\beta$ bands relative to that in the $\gamma$ band enhances the negative low-temperature thermopower, demonstrating that the relative scattering strengths of different Fermi-surface sheets provide an additional means of tuning thermoelectric transport near the Lifshitz transition. More broadly, our findings highlight the interplay between multiband Fermi-surface topology, particle--hole asymmetry, and energy-dependent quasiparticle scattering as a key determinant of anomalous thermoelectric behaviour in correlated metals.

The present analysis also points to several directions for further investigation. While we have retained the full intraband impurity collision operator beyond the conventional relaxation-time approximation, spin--orbit coupling (SOC) and interband scattering have been neglected. Incorporating these effects would allow us to assess their influence on the magnitude and anisotropy of the thermoelectric coefficients and to establish a more complete description of transport near the Lifshitz transition. It would also be interesting to examine how vertex corrections to electron--electron scattering modify the thermoelectric response~\cite{OssadnikPhysRevB.87.035129}, and to extend the present analysis to the anomalous elastocaloric response of Sr$_2$RuO$_4$, where electronic correlations may play an important role~\cite{Li2022}.

\section*{Acknowledgment} 
We acknowledge Snehasish Nandy for many fruitful discussions. We acknowledge the National Supercomputing Mission (NSM) for providing computational resources on PARAM Ananta at IIT Gandhinagar, implemented by C-DAC and supported by the Ministry of Electronics and Information Technology (MeitY) and the Department of Science and Technology (DST), Government of India. We also acknowledge the High Performance Computing (HPC) cluster at IIT Gandhinagar, where part of the numerical calculations were performed. A.S. acknowledges support from ANRF, DST, India
(File No. ANRF/ECRG/2024/003287/PMS and ANRF/ARG/2025/005337/PS). N.~C. acknowledges the Council of Scientific and Industrial Research (CSIR), Government of India, for providing the SRF fellowship.

\bibliography{reference}

\end{document}